\documentclass[10pt,journal]{IEEEtran}
\usepackage{amsmath,color,amsfonts}
\usepackage{algorithmic}
\usepackage{array}
\usepackage[caption=false,font=normalsize,labelfont=sf,textfont=sf]{subfig}
\usepackage{textcomp}
\usepackage{stfloats}
\usepackage{url}
\usepackage{verbatim}
\usepackage{graphicx}
\usepackage{amssymb}
\def\BibTeX{{\rm B\kern-.05em{\sc i\kern-.025em b}\kern-.08em
    T\kern-.1667em\lower.7ex\hbox{E}\kern-.125emX}}
\usepackage{balance}
\usepackage{cite}
\usepackage{algorithm}

\usepackage{algorithmic}
\usepackage{amsthm}
\usepackage{booktabs}

\usepackage{xpatch}
\usepackage{microtype}
\usepackage{etoolbox}

\makeatletter
\patchcmd{\thebibliography}
{\section*{\refname}}
{\section*{\refname}\vspace{-0.3em}}
{}{}
\makeatother

\usepackage{amssymb} 

\begin{document}

\setlength{\abovedisplayskip}{0pt}
\setlength{\belowdisplayskip}{0pt}
\setlength{\abovedisplayskip}{2pt}
\setlength{\belowdisplayskip}{2pt}
	
	\setlength{\textfloatsep}{4pt plus 1pt minus 2pt}   
	\setlength{\floatsep}{4pt plus 1pt minus 2pt}       
	\setlength{\intextsep}{4pt plus 1pt minus 2pt}

\title{
User Admission and Power Control for URLLC \\ in Cell-Free Massive MIMO
}

\author{ 
	 Jianchen Zhu, Fengqing Wang, and Jing Xu

\vspace{-1.2cm} 

\thanks{Copyright (c) 20xx IEEE. Personal use of this material is permitted. However, permission to use this material for any other purposes must be obtained from the IEEE by sending a request to pubs-permissions@ieee.org.
{\it(Corresponding author: Jing Xu.)}
	J. Zhu, F. Wang and J. Xu are with the School of Communication and
Electronic Engineering, East China Normal University, Shanghai 200241,
China (e-mail: 52295904006@stu.ecnu.edu.cn; 51285904009@stu.ecnu.edu.cn; jxu@ce.ecnu.edu.cn).
}

}

\markboth{}%
{}

\renewcommand{\qedsymbol}{$\blacksquare$}

\makeatletter
\newcommand{\rmnum}[1]{\romannumeral #1}
\newcommand{\Rmnum}[1]{\expandafter\@slowromancap\romannumeral #1@}
\makeatother

\makeatletter
\xpatchcmd{\proof}{\@addpunct{.}}{}{}{}
\makeatother

\newcommand{\Gtil}{\tilde{\mathbf G}}
\newcommand{\gtil}{\tilde{\mathbf g}}

\newenvironment{myproof}
{\par\noindent}
{\hfill$\blacksquare$\par}

\makeatletter
\renewcommand{\maketag@@@}[1]{\hbox{\m@th\normalsize\normalfont#1}}%
\makeatother
\theoremstyle{definition}
\newtheorem{remark}{Remark}
\newtheorem{theorem}{Theorem}
\newtheorem{corollary}{Corollary}
\newtheorem{lemma}{Lemma}
\maketitle

\begin{abstract}
	This paper  studies user admission and power control (APC) for ultra-reliable
	low-latency communication (URLLC)-oriented cell-free massive multiple-input
	multiple-output (CF-mMIMO) systems under pilot reuse. Finite-blocklength
	reliability requirements are mapped to a target signal-to-interference-plus-noise
	ratio (SINR) to
	identify a large feasible set of  user equipment (UEs)
	 under
	access point (AP) power constraints.  We propose a
	Perron--Frobenius-based APC (PF-APC) framework.
Each AP--UE downlink power  is decomposed into the total downlink power allocated to a UE and an AP power fraction in the UE's serving set. 
For fixed power fractions, this yields a reduced-dimensional linear power inequality, enabling a spectral radius-based feasibility test and computation of the minimum UE power vector.
An exponentiated gradient update refines the power fractions, while matrix-free operations enable scalable feasibility testing and admission adjustment. 
	Results show that
	PF-APC improves the admitted UE ratio under heavy pilot reuse and achieves
	lower runtime than the considered  benchmarks in large-scale settings.
Further simulations evaluate gaps between predicted admission and actual SINR satisfaction
 under nonideal conditions.
\end{abstract}
\vspace{-1ex}
\begin{IEEEkeywords}
Cell-free massive MIMO,   Perron--Frobenius theory, URLLC, user admission, power control.
\end{IEEEkeywords}

\vspace{-2ex}
\section{Introduction}
\vspace{-1ex}
\IEEEPARstart{U}{ltra-reliable} 
 low-latency communication (URLLC) is a   5G and   6G  service that requires stringent reliability and latency guarantees~\cite{bennis2018urllc,hazra2024sixg}. 
In the short-packet regime, the achievable coding rate depends  on the received signal-to-interference-plus-noise ratio (SINR), the blocklength, and the decoding error probability\cite{polyanskiy2010finite}. 
With a fixed packet configuration and reliability target, URLLC reliability can be cast as an SINR feasibility problem via a  target threshold constraint\cite{he2021beamforming}.

Cell-free massive multiple-input multiple-output (CF-mMIMO), where distributed access points (APs) jointly serve user equipment (UEs), enhances macro diversity and coverage~\cite{ngo2017cellfree} while supporting URLLC-oriented short-packet transmission~\cite{nasir2021cellfree,lancho2023cellfree}.
However, limited coherence resources cause pilot reuse, while AP power
budgets constrain feasible power allocation~\cite{peng2023resource}.
When candidate UEs exceed the  serving capacity, not all quality of service requirements can
be satisfied simultaneously, making user admission control necessary~\cite{gao2026learning}.

The resulting admission problem is a mixed discrete-continuous  problem, since
binary UE selection is coupled with AP--UE power allocation over serving AP
sets. 
Moreover, pilot reuse introduces coherent interference, so admitting a
UE changes the interference experienced by other UEs and the power  consumption  at the admitted UE's
serving APs~\cite{ngo2017cellfree,bjornson2020scalable}.

Related admission control methods have used semidefinite relaxation,
deflation, and sparse optimization formulations
~\cite{matskani2008convex,liu2013jpac,shi2016smoothed}. 
However, embedding such optimization-based methods into admission search
can require repeated solutions of high dimensional feasibility
subproblems, which can become computationally costly as the network scales.
Although scalable power control methods have been developed  for CF-mMIMO systems~\cite{farooq2021utility,mai2022energy}, they assume all 
UEs can
be simultaneously served and
do not address admission control.
Learning-based admission control has also been studied for such
	systems~\cite{gao2026learning}, where a trained Graphormer
	guides Monte Carlo tree search.

	Motivated by the computational cost of repeated
	feasibility evaluations, we exploit the AP--UE
	power structure to develop an efficient APC framework without offline training.
By decomposing AP--UE powers into UE-level powers and AP
power fractions, we obtain linear inequalities for fixed
fractions, enabling a Perron--Frobenius (PF)-based admission
and power control (APC) framework, termed PF-APC.

The main contributions are summarized as follows.
\vspace{-0.5ex}
\begin{itemize}
	\item
	We formulate a URLLC-oriented APC problem for CF-mMIMO under pilot reuse, accounting for coherent  interference and per-AP power constraints.

	\item
For fixed AP power fractions, we derive a PF feasibility characterization. The resulting UE coupling matrix  captures  coherent and non-coherent interference, yielding a spectral radius-based feasibility test for
admission control.
	
\item We develop a scalable PF-based APC method  combining Perron gradient-based fraction refinement with admission adjustment. A matrix-free  implementation avoids dense interference coupling  matrix construction.
Simulations show improved admission performance under heavy pilot reuse and  lower runtime than the considered benchmarks.

\end{itemize}
\vspace{-3ex}

\section{System Model }
\vspace{-1ex}

Consider a downlink CF-mMIMO system with \(L\) APs, each equipped with \(N\) antennas, serving \(K\) single-antenna UEs. Let \(\mathcal L\) and \(\mathcal K\) denote the AP and UE sets. UE \(k\) is served by \(\mathcal S_k\subseteq\mathcal L\), and \(\mathcal K_\ell\!=\!\{k\in\mathcal K:\ell\in\mathcal S_k\}\) is the UE set served by AP \(\ell\). The AP--UE channel is modeled as \(\mathbf h_{\ell k}\!=\!\sqrt{\beta_{\ell k}}\mathbf g_{\ell k}\), 
where \(\beta_{\ell k}\) is the large-scale fading coefficient and \(\mathbf g_{\ell k}\) is the small-scale fading vector with independent and identically distributed \(\mathcal{CN}(0,1)\) entries.
The central processing unit (CPU) can obtain $\beta_{\ell k}$ from measurements described in~\cite{bjornson2020scalable}. 
	As $\beta_{\ell k}$ remains nearly constant over multiple coherence blocks~\cite{ngo2017cellfree}, the CPU determines serving AP sets and pilot assignments before uplink training.

Under time division duplexing,
each coherence block contains \(\!\tau_c\!\)
symbols, with \(\!\tau_p\!\) used for uplink training and
\(\!\tau_c-\tau_p\!\) for downlink payload transmission. Let \(\{\boldsymbol{\phi}_t\}_{t=1}^{\tau_p}\)
denote orthogonal 
unit-norm pilots. 
When  \(\!K\!\!>\!\!\tau_p\), pilot reuse is required.
UE \(k\) is assigned a pilot index 
\(\!t_k\!\in\!\{1,\!\ldots,\!\tau_p\}\), and
\(\mathcal G_t\!\!=\!\!\{k\!\in\!\mathcal K\!:\!t_k\!\!=\!t\}\) denotes the group of UEs
sharing  pilot \(t\).
With pilot power $p_p$, the  projected observation at AP  $\ell$ for UE $k$ is given by~\cite{ngo2017cellfree,peng2023resource}
\begin{equation}
	\mathbf y_{\ell k}^{\mathrm p}
	=
	\mathbf h_{\ell k}
	+
	\sum_{j\in\mathcal G_{t_k}\setminus\{k\}}
	\mathbf h_{\ell j}
	+
	\tilde{\mathbf z}_{\ell k}.
	\label{eq:projected_pilot}
\end{equation}
Herein, the second term is caused by pilot reuse,
and 
$\tilde{\mathbf z}_{\ell k}
	\!\sim\!
	\mathcal{CN}(
	\mathbf 0,
	\frac{\sigma^2}{\tau_p p_p}\mathbf I_N
	)
$
, with
\(\sigma^2\) denoting the Gaussian noise power.

Then, the linear minimum mean
square error (LMMSE) estimate of ${\mathbf h}_{\ell k}$ at AP $\ell$ is
\vspace{-0.5ex}
\begin{align}
	\hat{\mathbf h}_{\ell k}
	=
	\frac{\beta_{\ell k}}
	{\sum_{j\in\mathcal G_{t_k}}\beta_{\ell j}
		+
		\frac{\sigma^2}{\tau_p p_p}}
	\mathbf y_{\ell k}^{\mathrm p}.
	\label{eq:lmmse_estimate}
\end{align}
Moreover, the covariance of the estimate is
$
	\mathbb E\{\hat{\mathbf h}_{\ell k}\hat{\mathbf h}_{\ell k}^{H}\}
	=
	\gamma_{\ell k}\mathbf I_N,
	\label{eq:estimate_covariance}
$
where
$
	\gamma_{\ell k}
	\!=\!
	\frac{\beta_{\ell k}^2}
	{\sum_{j\in\mathcal G_{t_k}}\beta_{\ell j}
		+
		\frac{\sigma^2}{\tau_p p_p}}.
$
Thus, the estimation error
\(\tilde{\mathbf h}_{\ell k}=\mathbf h_{\ell k}-\hat{\mathbf h}_{\ell k}\)
 satisfies $
\tilde{\mathbf h}_{\ell k}
\sim
\mathcal{CN}\left(
\mathbf 0,
(\beta_{\ell k}-\gamma_{\ell k})\mathbf I_N
\right).
$

For downlink transmission, each AP performs maximum ratio transmission (MRT) precoding based on the
LMMSE estimates.
The transmitted signal from AP \(\ell\) is expressed as
$
	\mathbf x_\ell
	=
	\sum_{k \in\mathcal K_\ell}
	\sqrt{\rho_{\ell k}}\mathbf w_{\ell k}s_k,
	\label{eq:ap_signal}
$
where  $s_k$
denotes the data symbol for UE $k$, with \(\mathbb E\{|s_k|^2\}=1\),
	and \(\rho_{\ell k}\ge0\) is the transmission power between AP \(\ell\) and UE \(k\).
Herein, we set \(\rho_{\ell k}=0\) for 
\(\ell\notin\mathcal S_k\).
The MRT precoder is given by
$	\mathbf w_{\ell k}
	=
	\frac{\hat{\mathbf h}_{\ell k}}
	{\sqrt{\mathbb E\{\|\hat{\mathbf h}_{\ell k}\|^2\}}}
	=
	\frac{\hat{\mathbf h}_{\ell k}}
	{\sqrt{N\gamma_{\ell k}}},
	\label{eq:mrt_precoder}$
which satisfies \(\mathbb E\{\|\mathbf w_{\ell k}\|^2\}=1\). 
 The power constraint of each AP is 
$
	\sum_{k \in\mathcal K_\ell}\rho_{\ell k}
\!	\le \! P_\ell$, where \(P_\ell\) denotes the power budget of AP \(\ell\).
Then, the received signal at UE \(k\) is
\vspace{-1ex}
\begin{align}
	y_k
	&=
	\sum_{\ell=1}^{L}
	\mathbf h_{\ell k}^{H}\mathbf x_\ell
	+
	n_k,
	\label{eq:dl_received_signal}
\end{align}
where \(n_k\sim\mathcal{CN}(0,\sigma^2)\) is the receiver noise. 

\vspace{-0ex}
With the use-and-then-forget (UatF) bound~\cite{bjornson2017massive,ngo2017cellfree},  \(y_k\)  is decomposed into the desired signal \(\mathrm{DS}_k\), beamforming uncertainty \(\mathrm{BU}_k\), multiuser interference \(\mathrm{IN}_{kj}\), and noise term \(\mathrm{AN}_k\) as~(\ref{eq:uatf_received_signal}). 
	Taking expectations and collecting terms yields the SINR in~(\ref{eq:dl_sinr}), which is equivalent to~\cite[Eq.~(15)]{peng2023resource}.
Its denominator separates the coherent term from the other terms, facilitating the subsequent PF-based feasibility reformulation.

 \begin{figure*}[hb]
 	\vspace{-3.6ex}
 			\hrulefill
 \begin{align}
 	y_k
 &\!	=\!  \underbrace{\mathbb E
 \left\{
 	\sum_{\ell \in\mathcal S_k}  \sqrt{\rho_{\ell k}}	\mathbf h_{\ell k}^{H}
 \mathbf w_{\ell k} 
 \right\}s_k} _{ \mathrm{DS}_k   }  
+ \underbrace
{\left(\sum_{\ell \in\mathcal S_k}  \sqrt{\rho_{\ell k}}	\mathbf h_{\ell k}^{H}
 \mathbf w_{\ell k} -
 \mathbb E \left\{
 \sum_{\ell \in\mathcal S_k}  \sqrt{\rho_{\ell k}}	\mathbf h_{\ell k}^{H}
 \mathbf w_{\ell k} \right\}\right) s_k}_{ \mathrm{BU}_k  }
  	+	\sum_{j \neq k  } \underbrace{
 	\sum_{\ell \in\mathcal S_j} \sqrt{\rho_{\ell j}}	\mathbf h_{\ell k}^{H}
 	\mathbf w_{\ell j}s_j}_{\mathrm{IN}_{kj} }
 	+  \underbrace {n_k}_{\mathrm{AN}_k},
 	\label{eq:uatf_received_signal}
 \end{align}

 \vspace{-3.7ex}
 \end{figure*}
 	
 	\begin{figure*}[hb]
 	\hrulefill
 		\begin{align} 
 	\mathrm{SINR}_k
 	&= \frac{\mathbb{E} 	\{ \left|  \mathrm{DS}_k   \right|^2\}\!}{ \mathbb E \left\{  |\mathrm{BU}_k|^2  \right\} +  	\sum_{j \neq k  } \mathbb E \left\{  |\mathrm{IN}_{kj}|^2  \right\}  + \sigma^2    }
 =	\frac{
 		N\left(
 		\sum_{\ell\in\mathcal S_k}
 		\sqrt{\rho_{\ell k}\gamma_{\ell k}}
 		\right)^2
 	}
 	{
 		N
 		\sum_{j\in\mathcal G_{t_k}\setminus\{k\}}
 		\left(
 		\sum_{\ell\in\mathcal S_j}
 		\sqrt{\rho_{\ell j}\gamma_{\ell k}}
 		\right)^2
 		+
 		\sum_{j\in \mathcal K}
 		\sum_{\ell\in\mathcal S_j}
 		\rho_{\ell j}\beta_{\ell k}
 		+
 		\sigma^2
 	}.
 	\label{eq:dl_sinr}
 	\end{align}
 	\vspace{-3ex}
 \end{figure*}

For short-packet transmission, UE \(k\)  requires coding rate \(\!R_k^{\rm req}\!\!\!=\!\!D_k/n_{\mathrm d}\), where \(\!\!D_k\!\) bits are delivered over \(\!n_{\mathrm d}\!\!=\!\!\tau_c\!-\!\tau_p\) symbols with error probability \(\epsilon_k\). Under the finite-blocklength  approximation~\cite{polyanskiy2010finite}, the achievable rate \(R_k^{\rm FBL}\) at SINR \(\gamma\) is
\begin{equation}
	R_k^{\mathrm{FBL}}(\gamma)
	\approx
	\log_2(1+\gamma)
	-
	\sqrt{\frac{V(\gamma)}{n_{\mathrm d}}}
	\frac{Q^{-1}(\epsilon_k)}{\ln 2},
	\label{eq:fbl_rate}
\end{equation}
where \(\!V(\gamma)\!=\!1\!-\!(1+\gamma)^{-2}\!\) 
is the channel dispersion, and 
$Q^{-1}(x)$  is the inverse
 function of  $\!Q(x) \!\!=\!\! \frac{1}{\sqrt{2\pi}} \int_{x}^{\infty} e^{-t^2/2} dt$.
The SINR threshold \(\Gamma_k\) for UE \(k\) is selected as the smallest value satisfying
\(\!R_k^{\mathrm{FBL}}(\Gamma_k)\!\!\ge\!\! R_k^{\mathrm{req}}\!\).
Thus, UE \(k\) meets its URLLC target only if
	$\mathrm{SINR}_k\ge \Gamma_k$, where \(\Gamma_k\) depends on
	\(D_k\), \(n_{\mathrm d}\), and \(\epsilon_k\). Short blocklengths and
	stringent error targets  raise \(\Gamma_k\). Coherent interference from pilot
	reuse further cuts the feasibility margin and increases admission 
	sensitivity to power allocation.
Herein, all UEs are assumed to have identical URLLC requirements. Therefore, a common SINR threshold \(\Gamma\) is used. \vspace{-1em}\footnote{The proposed PF-APC framework can also be extended to
		accommodate UE-specific SINR thresholds $\Gamma_k$.}
\vspace{-1ex}

\section{User Admission and Power Control} 
\vspace{-1ex}
\subsection{Problem Formulation}
\vspace{-1ex}
The APC objective is to identify a large feasible UE set subject to the target SINR and per-AP power constraints. 
	The serving AP sets and pilot assignments
	are treated as given inputs and remain fixed throughout
	the APC procedure.
Since direct set selection is combinatorial, 
we evaluate a candidate UE set \(\mathcal U\) through the following power feasibility problem:
\begin{subequations}
	\begin{align}
	\mathcal F(\mathcal U):	\text{find}\quad &\rho_{\ell k}\ge 0,\quad \forall k\in\mathcal U,\ell\in\mathcal S_k, \\
		\text{s.t.}\quad
		& \mathrm{SINR}_k\ge \Gamma,\quad \forall k\in\mathcal U,\\
		& \sum_{k\in\mathcal U\cap\mathcal K_\ell}\rho_{\ell k}\le P_\ell,\quad \forall \ell\in\mathcal L.
	\end{align}
\end{subequations}
In \(\mathcal F(\mathcal U)\), $\mathrm{SINR}_k$ is evaluated by setting \(\rho_{\ell j}=0\) for \(j\notin\mathcal U\).

\vspace{-3ex} 
\subsection{Perron--Frobenius-Based APC} 
\vspace{-1ex} 
We now develop the proposed PF-APC method.
By decomposing each AP--UE power, the SINR constraints turn into linear power
inequalities and enable a PF feasibility test.

1) \textit{Feasibility for fixed power fractions}:
We first decompose the AP--UE power  as
$
 	\rho_{\ell k}\!=\!p_k\alpha_{\ell k},
$
 where \(p_k\) denotes the total downlink power for UE \(k\), and
 \(\alpha_{\ell k}\) is the AP power fraction  satisfying
$\sum_{\ell\in\mathcal S_k}\!\!\alpha_{\ell k}\!\!=\!\!1$.
 Denote the collection of
 power fractions by
 \(\boldsymbol\alpha\!\!=\!\!\{\alpha_{\ell k}\!\!:\!\!\ell\!\!\in\!\mathcal S_k,k\!\!\in\!\mathcal U\}\).
With $C\!\!\triangleq\!\max_{k\in\mathcal K}|\mathcal S_k|$, 
 fixing
\(\boldsymbol\alpha\) leaves only the variables \(\{p_k\}_{k\in\mathcal U}\),
reducing the number of power variables from
\(O(C|\mathcal U|)\) to \(O(|\mathcal U|)\).

Substituting \(\rho_{\ell j}=p_j\alpha_{\ell j}\) into 
\eqref{eq:dl_sinr}, we define, for \(j,k\in\mathcal U\),
$
c_{jk}
\triangleq
\sum_{\ell\in\mathcal S_j}
\sqrt{\alpha_{\ell j}\gamma_{\ell k}},
b_{jk}
\triangleq
\sum_{\ell\in\mathcal S_j}
\alpha_{\ell j}\beta_{\ell k}.
$
Denote \(\mathcal U_t\triangleq\mathcal U\cap\mathcal G_t\) as the admitted UEs sharing pilot \(t\), with \(\mathcal U_{t_k}\) representing the case of \(t=t_k\).
Starting from \(\mathrm{SINR}_k\ge\Gamma\), we substitute the above definitions,
divide both sides by  \(N\), and move the term
\(\frac{\Gamma}{N}p_k b_{kk}\) to the left-hand side, obtaining
\begin{align}
	p_k d_k
	\ge {}&
	\Gamma
	\sum_{j\in\mathcal U_{t_k}\setminus\{k\}}
	p_jc_{jk}^2
	+
	\frac{\Gamma}{N}
	\sum_{j\in\mathcal U\setminus\{k\}}
	p_jb_{jk}
	+
	\frac{\Gamma\sigma^2}{N},
	\label{eq:pf_rearranged}
\end{align}
where
$
d_k
\triangleq
c_{kk}^2-\frac{\Gamma}{N} b_{kk}.
$
 If \(d_k\le0\),
the SINR constraint of UE \(k\) is infeasible under the current power
fractions.
When \(d_k>0\), dividing
\eqref{eq:pf_rearranged} by \(d_k\) and stacking the resulting
inequalities gives
\begin{equation}
	\mathbf p
	\ge
	\mathbf H(\boldsymbol\alpha)\mathbf p
	+
	\mathbf q(\boldsymbol\alpha),
	\label{eq:pf_vector}
\end{equation}
where $\!\mathbf p\!\!=\!\![p_k]_{k\in\mathcal U}$,
$\!\mathbf q(\boldsymbol\alpha)\!\!=\!\![q_k]_{k\in\mathcal U}$ are column vectors,
with $\!q_k\!=\!\Gamma\sigma^2\!/(\!Nd_k\!)$. The interference coupling matrix  $\mathbf H(\boldsymbol\alpha)$ has entries
$[\mathbf H(\boldsymbol\alpha)]_{kj}\!=\!\!H_{kj}$,
with $H_{kk}\!=\!0$ and
%
%
%
\begin{align}
	H_{kj}
	=
	\frac{\Gamma}{d_k}
	\left(
	\mathbf 1_{\{t_j=t_k\}}c_{jk}^2
	+
	\frac{1}{N}b_{jk}
	\right).
\end{align}

According to the PF theory for nonnegative matrices~\cite{berman1994nonnegative}, we obtain the following 
 feasibility characterization.
 
 \textbf{Proposition 1.}
 For a fixed admitted set \(\mathcal U\) and fixed AP power fractions
\(\boldsymbol\alpha_k
 =\{\alpha_{\ell k}\}_{\ell\in\mathcal S_k}\), suppose \(d_k>0\) for all
 \(k\in\mathcal U\).  Then, \eqref{eq:pf_vector} has a nonnegative solution
 if and only if
 \begin{align}
 	\rho(\mathbf H(\boldsymbol\alpha))<1,
 \end{align}
 where \(\rho(\mathbf H(\boldsymbol\alpha))\) denotes the spectral radius of \(\mathbf H(\boldsymbol\alpha)\).
 
 When this condition holds, the minimal power vector is
 \begin{align}
 	\mathbf p^\star
 	=
 	\left(\mathbf I-\mathbf H(\boldsymbol\alpha)\right)^{-1}
 	\mathbf q(\boldsymbol\alpha).
 \end{align}

 In addition,
 the minimal power
vector should also obey
$\sum_{k\in\mathcal U\cap\mathcal K_\ell}\alpha_{\ell k}p_k^\star\le P_\ell.
$ 
The proof is given in Appendix~\ref{App}.

Then, we embed the test of Proposition~1 into admission
adjustment to obtain a feasible set without combinatorial search.

{
2) \textit{Power fraction update and admission}:
Proposition~1 shows that, for fixed power fractions, SINR feasibility is
determined by \(\rho(\mathbf H(\boldsymbol\alpha))\). We therefore
initialize the power fractions and iteratively refine them to reduce this
 metric.

Specifically,  the initialization of each power fraction is
\begin{align}
	\alpha_{\ell k}^{(0)}
	=
	\frac{\widetilde{\alpha}_{\ell k}}
	{\sum_{m\in\mathcal S_k}\widetilde{\alpha}_{mk}}.
	\label{eq:alpha_initialization}
\end{align}
Herein,
${\widetilde{\alpha}_{\ell k}}=\frac{\beta_{\ell k}^2}{\beta_{\ell k}+
\sum_{i\in\mathcal U_{t_k}\setminus{\{k\}}}
\gamma_{\ell i}}
$, which  favors APs with strong channels to UE $k$ and weak pilot contamination.


At differentiable points,
the Perron gradient component is
\begin{align}
	g_{\ell k}(\boldsymbol\alpha)
	=
	\frac{\partial\rho(\mathbf H(\boldsymbol\alpha))}
	{\partial\alpha_{\ell k}}
	=
	\frac{
		\mathbf u^T
		\left(
		\frac{\partial\mathbf H(\boldsymbol\alpha)}
		{\partial\alpha_{\ell k}}
		\right)
		\mathbf v
	}{
		\mathbf u^T\mathbf v
	},
	\label{eq:perron_gradient}
\end{align}
where \(\!\mathbf u\!\) and \(\!\mathbf v\!\) are the left and right Perron
vectors of \(\!\mathbf H(\boldsymbol\alpha)\), respectively. Its expanded expression is derived  in Appendix~\ref{App2}.

Since
\(\boldsymbol\alpha_k\)
lies on a simplex, at iteration \(n\), we use the exponentiated gradient (EG) update with  step size \(\eta_n\) as below:
\begin{align}
	\alpha_{\ell k}^{(n+1)}
	=
	\frac{
		\alpha_{\ell k}^{(n)}
		\exp\!\left[-\eta_n
		g_{\ell k}(\boldsymbol\alpha^{(n)})\right]
	}{
		\sum_{m\in\mathcal S_k}
		\alpha_{mk}^{(n)}
		\exp\!\left[-\eta_n
		g_{mk}(\boldsymbol\alpha^{(n)})\right]
	}.
	\label{eq:EG}
\end{align}
}

\textbf{Proposition 2.}
For the current \(\boldsymbol\alpha\) satisfying
$\alpha_{\ell k}>0$ and $d_k(\boldsymbol\alpha)>0$, let \(\boldsymbol\alpha(\eta)\) denote the EG
candidate update generated by \eqref{eq:EG} with step size \(\eta\). At
differentiable points,
\begin{align}
	\left.
	\frac{d}{d\eta}
	\rho\!\left(\mathbf H(\boldsymbol\alpha(\eta))\right)
	\right|_{\eta=0}
	\le0.
		\vspace{-1ex}
\end{align}
Thus, the EG direction does not increase the spectral radius to first
order. The proof is given in Appendix~\ref{App2}.

However, direct computation of \(\mathbf u\), \(\!\mathbf v\) and   \(\rho(\mathbf H(\boldsymbol\alpha))\)  requires 
forming the dense  matrix. We therefore 
 adopt a matrix-free
 implementation, where
\(\mathbf H(\boldsymbol\alpha)\) is accessed through
$
\mathbf H_{\rm op}(\mathbf x)\!=\!\mathbf H(\boldsymbol\alpha)\mathbf x,
\mathbf H_{\rm op}^{T}(\mathbf y)\!=\!\mathbf H^T(\boldsymbol\alpha)\mathbf y.
$
Then, the Perron vectors and the Collatz--Wielandt (CW) upper bound are computed through matrix-free
power iterations. 
Specifically, for any positive vector \(\mathbf z\), $
\rho(\mathbf H(\boldsymbol\alpha))
\leq
\bar\rho(\boldsymbol\alpha;\mathbf z)
\triangleq
\max_{k\in\mathcal U}
\frac{[\mathbf H_{\rm op}(\mathbf z)]_k}{z_k}.
$
Hence, \(\bar\rho(\boldsymbol\alpha;\mathbf z)\!<\!1\) certifies that \(\rho(\mathbf H(\boldsymbol\alpha))<1\).
 At each EG iteration, backtracking accepts the first step that decreases the CW  bound; otherwise, the
current power fractions are retained.

After updating \(\boldsymbol\alpha\), 
we check the admitted set  using Proposition~1.
If \(d_k>0\) and the spectral condition is
confirmed, the minimal power vector is
computed by  the fixed-point iteration
$
\mathbf p^{(n+1)}
=
\mathbf H_{\rm op}(\mathbf p^{(n)})+\mathbf q(\boldsymbol\alpha).
$
We then check the AP power budgets using $\mathbf p^\star$ and, if they are satisfied, recover $\rho_{\ell k}=p_k^\star\alpha_{\ell k}$.
If any test fails, one UE is removed as specified in Algorithm~\ref{alg:pf_apc}.



%

The admission procedure terminates in at most \(K\) rounds. 
For
$
\!s_\ell(\mathbf x)
\!\!\!=\!\!\!\!
\sum_{j:\ell\in\mathcal S_j}\!\alpha_{\ell j}x_j,
$
we have
$\!\!
[\mathbf H_{\rm op}(\!\mathbf x\!)]_k
\! \!=\!
\frac{\Gamma}{d_k}\!\!\left[
\sum_{\!j\in{\mathcal U_{t_k}}\!\!\setminus\!\{k\}}
c_{jk}^2x_j
\!\!+\!\!
\frac{1}{N}
\!\left(\!
\sum_{\ell=1}^{L}\!\beta_{\ell k}s_\ell(\mathbf x)\!\!-\!\!b_{kk}x_k
\!\right)\!
\right]\!$.
Thus, one operator product costs
$
T_H=
O\!\left(
\sum_{t=1}^{\tau_p}|{\mathcal U}_t|^2 +C|\mathcal U|+L|\mathcal U|
\right)
$.
For a fixed number of EG updates, one refinement costs
\(O((I_{\rm pow}+I_{\rm fp})T_H)\), where \(I_{\rm pow}\) and
\(I_{\rm fp}\) denote the Perron-vector and power fixed-point iteration
counts.
\begin{algorithm}[t]
	\caption{PF-APC}
	\label{alg:pf_apc}
	\begin{algorithmic}[1]
		\REQUIRE $\mathcal K$, $\{\mathcal S_k\}$, $\{\mathcal G_t\}$,
		$\Gamma$, $\{P_\ell\}$
		\ENSURE $\mathcal U$ and $\{\rho_{\ell k}\}$
		
		\STATE $\mathcal U\leftarrow\mathcal K$
		\WHILE{$\mathcal U\neq\emptyset$}
		\STATE Initialize $\boldsymbol\alpha$ and compute $\{d_k\}$
		
		\IF{$\min_{k\in\mathcal U}d_k>0$}
		\STATE  Refine $\boldsymbol\alpha$ by  EG updates and obtain
		$\{d_k\},(\bar\rho,\mathbf u,\mathbf v)$
		\ENDIF
		
		\IF{$\min_{k\in\mathcal U}d_k\leq0$}
		\STATE $k^\star\leftarrow\arg\min_{k\in\mathcal U}d_k$
		
		\ELSIF{$\bar\rho\geq1$}
		\STATE $\xi_k\leftarrow
		v_k[\mathbf H^T\mathbf u]_k+
		u_k[\mathbf H\mathbf v]_k$
		\STATE $k^\star\leftarrow\arg\max_{k\in\mathcal U}\xi_k$
		
		\ELSE
		\STATE Compute $\mathbf p^\star$ and
		$\mathcal L_{\rm ov}\leftarrow
		\{\ell:\sum_{k\in\mathcal U}\alpha_{\ell k}p_k^\star>P_\ell\}$
		
		\IF{$\mathcal L_{\rm ov}=\emptyset$}
		\STATE $\rho_{\ell k}\leftarrow p_k^\star\alpha_{\ell k}$;
		\textbf{return} $\mathcal U,\{\rho_{\ell k}\}$
		\ENDIF
		
		\STATE $k^\star\leftarrow
		\arg\max_{k\in\mathcal U}
		\sum_{\ell\in\mathcal S_k\cap\mathcal L_{\rm ov}}
		\frac{\alpha_{\ell k}p_k^\star}{P_\ell}$
		\ENDIF
		
		\STATE $\mathcal U\leftarrow\mathcal U\setminus\{k^\star\}$
		\ENDWHILE
		\STATE \textbf{return} $\emptyset$
	\end{algorithmic}
\end{algorithm}

\vspace{-3ex}

	{\section{Extension to Nonideal Conditions}
\vspace{-1ex}
 To examine how nonideal conditions affect 
 feasibility, we extend the system model to include hardware impairments (HWI) and channel aging. Hardware quality and  temporal correlation parameters are assumed known to the CPU, while channel estimation and precoding remain local to the APs.

The delay between channel estimation and data transmission may render the  channel state information (CSI) outdated. As in \cite{jiang2021impact}, the training and data channels, $\mathbf h_{\ell k}^{\rm tr}$ and  $\mathbf h_{\ell k}^{\rm d}$, satisfy
\begin{align}
	\mathbf h_{\ell k}^{\rm d}
	=
	a_k\mathbf h_{\ell k}^{\rm tr}
	+
	\sqrt{1-a_k^2}\,\mathbf e_{\ell k},
	\label{eq:imp_channel_aging}
\end{align}
where $a_k\in[0,1]$ is the temporal correlation
coefficient, and
$\mathbf e_{\ell k}\sim
\mathcal{CN}(\mathbf0,\beta_{\ell k}\mathbf I_N)$
is  the independent
innovation component.

In practice, nonideal hardware can introduce residual signal distortions. 
During uplink training, let $\kappa_t^{\rm UE}$ and
$\kappa_r^{\rm AP}$ denote UE transmit and AP receive
hardware quality factors, respectively.
The corresponding distortion terms are modeled as\cite{zhang2018performance}
\begin{align}
	\boldsymbol \eta_{k,t}^{\rm p}
	&\sim
	\mathcal{CN}\!\left(
\mathbf0,p_p(1-\kappa_t^{\rm UE})\mathbf I_{\tau_p}
	\right),\\[-1ex]
\!\!	\!\!\boldsymbol\eta_{\ell,r}^{\rm p}[q]\!\!
\mid\!\!\{\mathbf h_{\ell j}^{\rm tr}\!\}
& \!\sim\!
	\mathcal{CN}\! \Big(\!
	\mathbf0,\!
	(1\!-\!\kappa_r^{\rm AP})p_p
	\operatorname{diag}\! \Big\{  \!
	\!\sum_{j=1}^{K}
	\mathbf h_{\ell j}^{\rm tr}
	(\mathbf h_{\ell j}^{\rm tr})^H\! \Big\}\!\Big),
\end{align}
where \(\boldsymbol\eta_{\ell,r}^{\rm p}[q]\) is the
\(q\)-th column of
\(\boldsymbol\eta_{\ell,r}^{\rm p}\in\mathbb C^{N\times\tau_p}\).

With $q_{\rm p}\triangleq\kappa_t^{\rm UE}\kappa_r^{\rm AP}$,
the  observation vector is 
\begin{align}
	&\mathbf y_{\ell k}^{\rm p,imp}
	=\sqrt{q_{\rm p}}
	\sum_{j\in\mathcal G_{t_k}}
	\mathbf h_{\ell j}^{\rm tr}
	+\tilde{\mathbf z}_{\ell k}
	\notag\\[-1ex]
	&+\frac{1}{\sqrt{\tau_p p_p}}
	\Big(
	\sqrt{\kappa_r^{\rm AP}}
	\sum_{j=1}^{K}
	\mathbf h_{\ell j}^{\rm tr}
	(\boldsymbol\eta_{j,t}^{\rm p})^H
	+\boldsymbol\eta_{\ell,r}^{\rm p}
	\Big)\boldsymbol\phi_{t_k}.
	\label{eq:imp_pilot_obs}
\end{align}
Then, the LMMSE estimate can be given as
$
	\hat{\mathbf h}_{\ell k}^{\rm tr,imp}
	=\frac{\sqrt{q_{\rm p}}\beta_{\ell k}}
	{\Psi_{\ell k}^{\rm imp}}
	\mathbf y_{\ell k}^{\rm p,imp},	\label{eq:imp_lmmse}
$
where 
$
	\Psi_{\ell k}^{\rm imp}
	\!\!=\!\!
	q_{\rm p}\sum_{j\in\mathcal G_{t_k}}\beta_{\ell j}
\!\!	+\!\!
	\frac{1-q_{\rm p}}{\tau_p}
	\sum_{j=1}^{K}\beta_{\ell j}
\!\!	+\!\!
	\frac{\sigma^2}{\tau_p p_p}.
$
The estimate has covariance
$\gamma_{\ell k}^{\rm imp}\mathbf I_N$,
where
$\gamma_{\ell k}^{\rm imp}
\!\! =\!\!\frac{q_{\rm p}\beta_{\ell k}^2} {\Psi_{\ell k}^{\rm imp}}$.
Accordingly, the  MRT
precoder is given as
$
	\mathbf w^{\rm imp}_{\ell k}
	=
	\frac{\hat{\mathbf h}_{\ell k}^{\rm tr,imp}}
	{\sqrt{N\gamma_{\ell k}^{\rm imp}}}.
$

For downlink transmission, let $\kappa_t^{\rm AP}$
and $\kappa_r^{\rm UE}$ denote the AP transmit and
UE receive hardware quality coefficients,
respectively.
The actual  AP transmit signal is modeled as
\begin{align}
	\mathbf x_{\ell}^{\rm imp}
	=
	\sqrt{\kappa_t^{\rm AP}}
	\sum_{i\in\mathcal K_{\ell}}
	\sqrt{\rho_{\ell i}}\,
	\mathbf w_{\ell i}^{\rm imp}{ s_i}
	+
	\boldsymbol{\eta}_{\ell,t}^{\rm d},
\end{align}
where
$\boldsymbol\eta_{\ell,t}^{\rm d}\!\mid\!	\{\mathbf w^{\rm imp}_{\ell i}\}
\sim\mathcal{CN}(\mathbf0,\mathbf C_{\ell,t}^{\rm d})$, and
\begin{equation}
	\mathbf C_{\ell,t}^{\rm d}
	=
	(1-\kappa_t^{\rm AP})
	\sum_{i\in\mathcal K_\ell}
	\rho_{\ell i}
	\operatorname{diag}
	(\mathbf w^{\rm imp}_{\ell i} (\mathbf w_{\ell i}^{\rm imp})^{H}).
	\label{eq:imp_tx_cov}
\end{equation}

The received signal at UE $k$ is
\begin{equation}
	y_k^{\rm imp}
	=\sqrt{\kappa_r^{\rm UE}}\,r_k
	+\eta_{k,r}^{\rm d}+n_k,
	\label{eq:imp_received_signal}
\end{equation}
where $\!r_k\!\!=\!\!\!\sum_{\ell=1}^{L}\!
(\mathbf h_{\ell k}^{\rm d})^H
\mathbf x_\ell^{\rm imp}$.
Given the channels and precoders,
$\eta_{k,r}^{\rm d}$ is zero-mean Gaussian
with variance $(1-\kappa_r^{\rm UE})P_{k,\rm in}$, where
$
	P_{k,\rm in}
\!	= \! \mathbb E\{|r_k|^2
\!	\mid \! \{\mathbf h_{\ell k}^{\rm d}\}, \{\mathbf w_{\ell i}^{\rm imp} \}    \}.
	\label{eq:imp_input_power}
$
Applying the UatF bound as in the ideal
case and using $\rho_{\ell i}=p_i\alpha_{\ell i}$,
the resulting SINR is
\begin{equation}
	\mathrm{SINR}_k^{\rm imp}
	=\frac{g_kp_k}
	{\displaystyle\sum_{i\in\mathcal U}
		\zeta_{ki}p_i-g_kp_k+\sigma^2},
	\label{eq:imp_sinr}
	\vspace{-1ex}
\end{equation}
where
$
g_k
	=
	\kappa_t^{\rm AP}\kappa_r^{\rm UE}a_k^2N
	\Big(
	\sum_{\ell\in\mathcal S_k}
	\sqrt{\alpha_{\ell k}\gamma_{\ell k}^{\rm imp}}
	\Big)^2.
$
Let
$\xi_t=\kappa_r^{\rm AP}(1-\kappa_t^{\rm UE})/\tau_p$,
$\xi_r=(1-\kappa_r^{\rm AP})/\tau_p$,
and $b_{ik}=\sum_{\ell\in\mathcal S_i}
\alpha_{\ell i}\beta_{\ell k}$.
The coupling coefficient $\zeta_{ki}$ is given by
\eqref{eq:imp_coupling_gain}.
For brevity, the intermediate derivation steps are omitted.

	\begin{figure*}[!b]
			\vspace{-3.5ex}
	\hrulefill
		\vspace{-0.3ex}
	{	\begin{align}
		\zeta_{ki}
		&=
		b_{ik}
		\!+\!\kappa_t^{\rm AP}a_k^2N
		\!\!\left(q_{\rm p}\mathbf1_{\{t_i=t_k\}}\!\!+\!\!\xi_t\right)\!\!
		\Big(\!
		\sum_{\ell\in\mathcal S_i}
		\frac{\sqrt{\alpha_{\ell i}}\beta_{\ell k}}
		{\sqrt{\Psi_{\ell i}^{\rm imp}}}\!
		\Big)^2
		\!\!\!	+\!
		a_k^2
		\left[
		\xi_r\!\!+\!\!(1\!\!-\!\!\kappa_t^{\rm AP})
		\left(q_{\rm p}\mathbf1_{\{t_i=t_k\}}+\xi_t\right)
		\right]
		\sum_{\ell\in\mathcal S_i}
		\frac{\alpha_{\ell i}\beta_{\ell k}^2}
		{\Psi_{\ell i}^{\rm imp}}.
		\label{eq:imp_coupling_gain}
	\end{align}
}
\end{figure*}

In large-scale CF-mMIMO systems, we adopt uniform scalar quantization~\cite{gray1998quantization} to mitigate the fronthaul overhead of reporting $\beta_{\ell k}$.
To handle the wide dynamic range of $\beta_{\ell k}$, quantization is performed in the
dB domain, where
$\beta_{\ell k}^{\rm dB}\!\!=\!\!10\log_{10}\beta_{\ell k}$.
For the range
$[\beta_{\min}^{\rm dB},\beta_{\max}^{\rm dB}]$,
the $b$ bit step size is
$\Delta_b\!\!=\!\!(\beta_{\max}^{\rm dB}
\!\!-\!\!\beta_{\min}^{\rm dB})/(2^b\!-\!1)$.
Each AP transmits the quantization index
$
	m_{\ell k}=\operatorname{round}\left(
	\frac{\beta_{\ell k}^{\rm dB}
		-\beta_{\min}^{\rm dB}}{\Delta_b}
	\right).
$
The CPU reconstructs the coefficient as
	\vspace{-1ex}
\begin{equation}
	\hat{\beta}_{\ell k}
	=10^{(\beta_{\min}^{\rm dB}
		+m_{\ell k}\Delta_b)/10}.
		\vspace{-1ex}
\end{equation}

For fixed $\boldsymbol\alpha$, the nonideal SINR
constraints retain the same linear power inequality
structure. The PF analysis therefore follows with updated
coefficients and is omitted for brevity.
}

\vspace{-2ex}
\section{Numerical Results}
\vspace{-1ex}
In this section, we consider a CF-mMIMO network with \(L=16\) APs and \(K=40\) UEs uniformly
distributed over a \(1\,{\rm km}\times1\,{\rm km}\) area. Each AP has
\(N=9\) antennas, and the AP/UE heights are \(15\) m/\(1.6\) m \cite{peng2023resource}. Large-scale
fading follows the 3GPP TR 38.901 urban macro model~\cite{3gpp38901}. The noise
power is \(-105\) dBm~\cite{peng2023resource}, and \(P_\ell=0.2\) W\cite{ngo2017cellfree}.
For finite-blocklength  transmission,  we set \(D_k=256\) bits, \(\tau_c=200\), \(\tau_p=10\), and
\(\epsilon_k\!=\!10^{-5}\), which gives  \(\Gamma\!=\!3.84\) dB. 
Inspired by
\cite{ngo2018total}, we select a subset
of APs for each UE based on $\beta_{\ell k}$. 
 In our simulations, candidate APs for UE $k$ have
gains within 40 dB of its strongest AP and are ranked
by decreasing $\beta_{\ell k}$.
APs are added to $\mathcal S_k$ until 
the sum of their $\beta_{\ell k}$ reaches 95\% of the sum over all candidate APs, 
 or 10 APs have been selected.
Pilot assignment follows a  greedy rule minimizing
the accumulated large-scale fading overlap. UEs are processed in increasing index order. The first \(\tau_p\) UEs receive distinct orthogonal pilots.
 Each remaining UE \(k\) is assigned as
 \vspace{-1ex}
\begin{equation}
	t_k=\arg\min_{t\in\{1,\ldots,\tau_p\}}
	\sum_{\substack{i<k:t_i=t}}\sum_{\ell=1}^{L}
	\beta_{\ell k}\beta_{\ell i}.
\end{equation} 
 If multiple pilots have the same minimum overlap score,
the pilot with the smallest index is selected.
 All simulations were conducted using MATLAB R2024b
	on a computer equipped with an Intel Core i7-14700 processor
	and 32 GB of memory.

\begin{figure}[t]
	\vspace{-4ex}
	\centering
\includegraphics[width=2.9in]{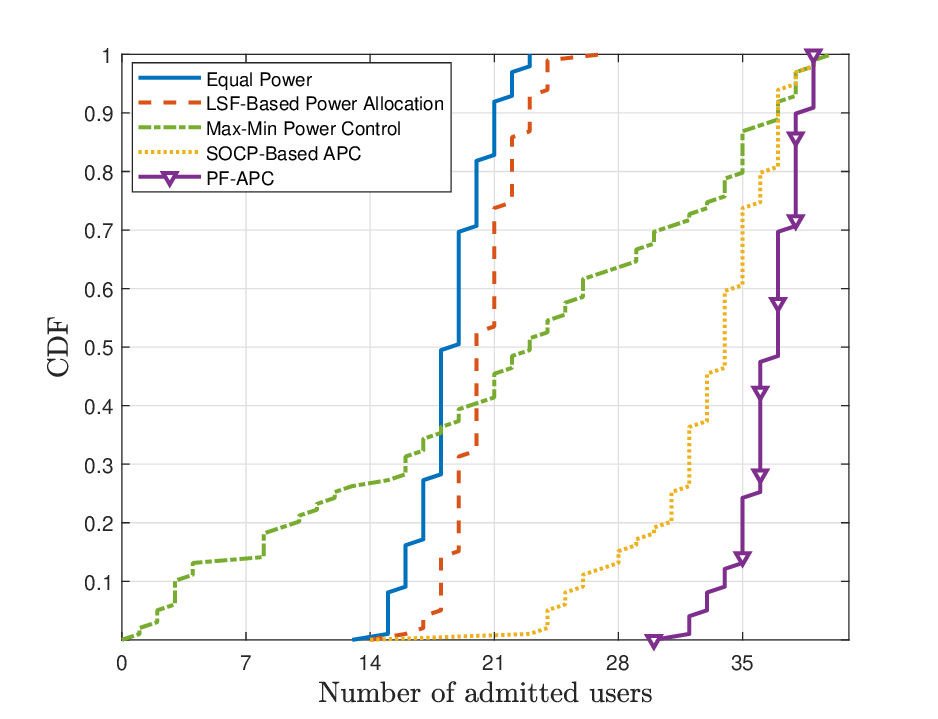}
	\vspace{-3ex}
	\caption{ {Cumulative distribution of the number of admitted UEs.
	}} 
	\label{fig2_CDF}
\end{figure}

Fig.~\ref{fig2_CDF} shows the cumulative distribution function (CDF) of the number of admitted UEs  over 100 independent network realizations. The
baselines are Equal Power, which equally splits each AP's power among its
served UEs; large-scale fading (LSF)-based power allocation, which uses large-scale fading
weights~\cite{bjornson2020scalable}; and Max-Min, adapted from the
downlink max-min power control in~\cite{ngo2017cellfree}. For fairness, these three baselines use the same admission adjustment rule: if any
UE violates the target SINR, the UE with the smallest 
\(\mathrm{SINR}_k/\Gamma\) is removed.
	A second-order cone programming (SOCP)-based method
	(see Appendix~\ref{app3}) is also considered,
	for which we use CVX 2.2 with MOSEK 11.1.10
	as the solver.
PF-APC shifts the CDF toward the high admission region and supports more UEs,
since its spectral radius-based update refines the AP power fractions by
considering the interference coupling among admitted UEs.

\begin{figure}[t]
		\vspace{-2ex}
	\centering
	\includegraphics[width=2.9in]{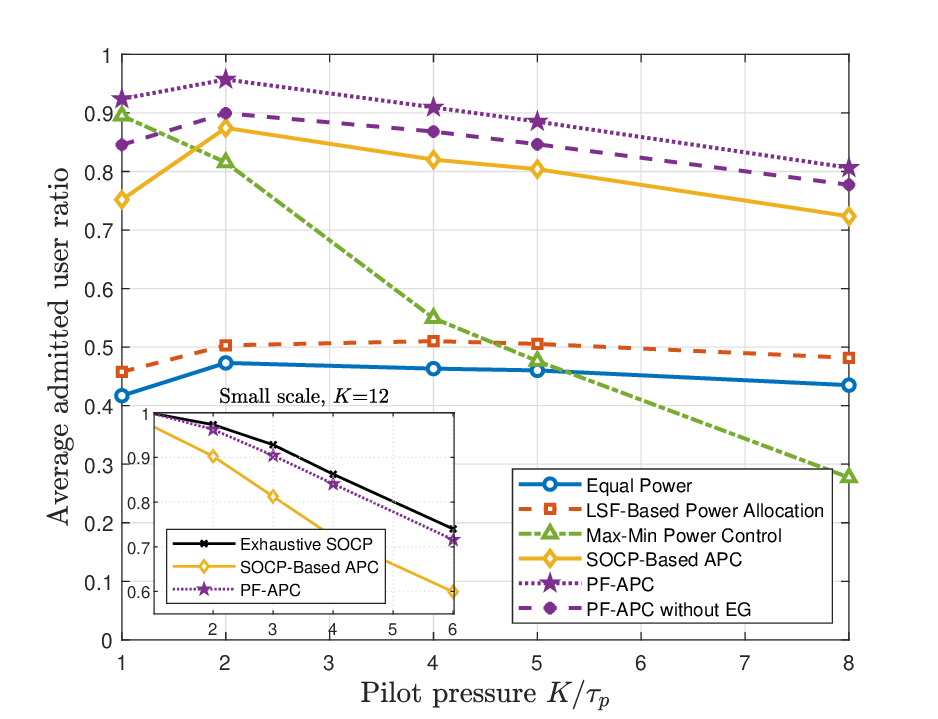}
	\vspace{-2ex}
	\caption{ {Average admitted UE ratio versus pilot pressure \(K/\tau_p\) with   \(K=40\).
			The inset shows the small-scale comparison with exhaustive SOCP for \(K=12\).
	}} 
	\label{fig3_PP}
\end{figure}

Fig.~\ref{fig3_PP} shows the average admitted UE ratio versus pilot pressure
\(K/\tau_p\) over  100 network realizations. PF-APC achieves the highest ratio by incorporating
coherent interference into
\(\mathbf H(\boldsymbol\alpha)\), while its gain over the  counterpart without EG confirms
the benefit of spectral radius-based fraction refinement.
The SOCP-based benchmark becomes less effective under heavy pilot reuse as it fixes inter-group interference.
In the inset, the exhaustive SOCP reference searches UE subsets in decreasing 
set size and solves the SOCP feasibility problem for each candidate subset.
PF-APC stays within a small average admitted ratio gap of this reference,
without exhaustive enumeration.

\begin{figure}[t]
	\centering
	\vspace{-2.2ex}
	\includegraphics[width=2.8in]{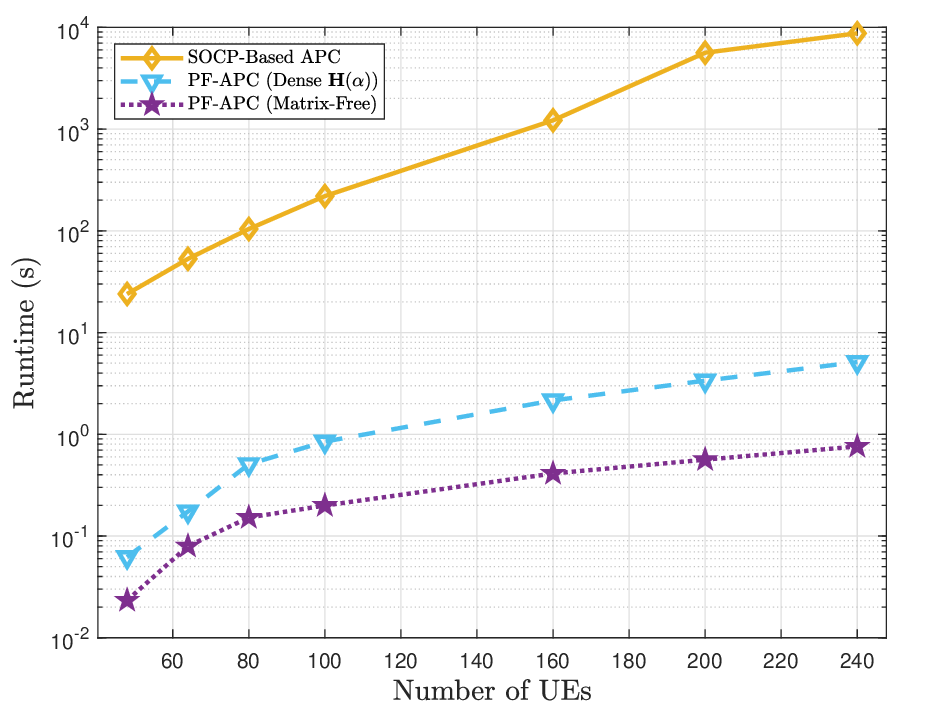}
	\vspace{-3ex}
	\caption{
			Average runtime versus network size ($L=K$)
			over 10 independent network realizations; all compared methods admit all UEs in every realization.
	}
	\label{fig4_time}
\end{figure}

Fig.~\ref{fig4_time} complements the complexity discussion by evaluating
the  runtime and showing the benefit of the matrix-free
implementation.  For the considered systems, APC
decisions should be computed efficiently under stringent 
timescales. 
	With a fixed deployment area and per-AP power budget,
	the AP density and total power budget increase as
	$L=K$ grows, while $K/\tau_p=4$ keeps the pilot
	reuse ratio fixed.
	All compared methods
	admit all UEs in all 10 network realizations,
	allowing
	runtime to be compared at the same admission ratio. The
SOCP-based runtime grows rapidly with \(K\), while PF-APC (Matrix-Free)
remains below one second up to \(K=240\). 
Compared with PF-APC (Dense
\(\mathbf H(\boldsymbol\alpha)\)), avoiding explicit construction of \(\mathbf H(\boldsymbol\alpha)\) reduces runtime by about one order of magnitude.

\begin{figure}[h]
	\centering
	\vspace{-1ex}
	\includegraphics[width=2.7in]{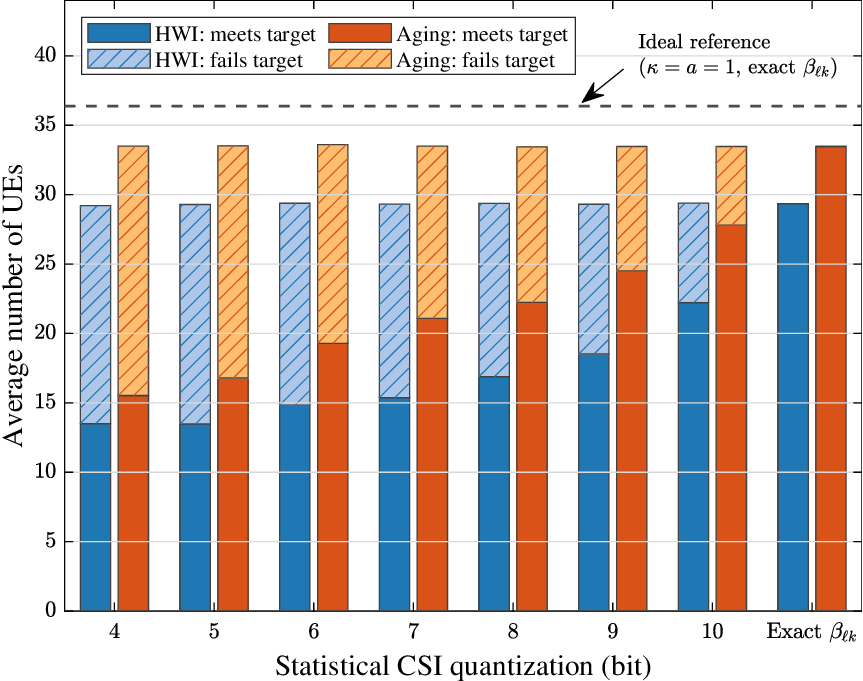}
	\vspace{-2.5ex}
	{	\caption{Average numbers of admitted UEs  under quantized statistical CSI:
			hardware impairments ($\kappa=0.98$, $a=1$)
			and channel aging ($\kappa=1$, $a=0.9$).}
	\label{fig5_admission_gap}} 
	\vspace{-1ex}
\end{figure}

All hardware quality coefficients are set to $\kappa$, and $a_k=a$ for all UEs. Fig.~\ref{fig5_admission_gap} evaluates PF-APC under HWI or channel aging with quantized statistical CSI over  100 network topologies.
Each large-scale fading coefficient is  quantized with $b$ bits over $[-155,-50]$ dB, which covers all $\beta_{\ell k}$ in the simulations. The CPU uses the reconstructed values for serving AP selection, pilot assignment, admission control, and power allocation.
These decisions are held fixed, and the admitted UEs’ SINRs are evaluated with exact $\beta_{\ell k}$ under the same nonideal model. A relative tolerance of $10^{-3}$ is used
when checking the SINR constraints numerically.
The total bar is the CPU-predicted admission, and the solid and hatched portions are the admitted UEs that meet and fail the target. With exact $\beta_{\ell k}$, PF-APC admits about 29 (HWI) and 33 (aging) UEs on average, all meeting the target. Quantization introduces a gap between predicted admission and actual SINR satisfaction, which narrows with increasing resolution.

%

%

\vspace{-2ex}
\section{Conclusion}
\vspace{-1ex}
This paper proposed a PF-APC framework for URLLC-oriented CF-mMIMO under
pilot reuse. By reformulating  SINR feasibility for fixed fractions as a power
inequality, PF-APC links admission to a spectral radius condition and
improves this metric through EG updates.
 Results 
demonstrate that PF-APC provides a scalable  feasibility test for admission control in the  considered systems.
{The PF-based feasibility certificate is conditional
	on the assumed SINR model and CPU-side statistical CSI. HWI and channel aging shrink the admissible set, while quantized large-scale CSI can cause optimistic admission, leaving some admitted UEs below their actual SINR targets.
Future work will explore robust certification, joint AP selection and pilot assignment with APC, and heterogeneous URLLC requirements under nonuniform AP/UE deployments.
	 }

\vspace{-1ex}

\vspace{-1ex}
\appendices
\section{Proof of Proposition~1}\label{App}
\vspace{-1ex}
\begin{myproof}
	
	For fixed \(\mathcal U\) and \(\boldsymbol\alpha\), suppose that
	\(d_k>0\) for all \(k\in\mathcal U\). Then the SINR
	constraints are equivalent to
	\begin{align}
		\mathbf p\ge
		\mathbf H(\boldsymbol\alpha)\mathbf p
		+\mathbf q(\boldsymbol\alpha),
		\label{eq:appendix_pf_ineq}
	\end{align}
	where \(\mathbf H(\boldsymbol\alpha)\ge0\) and
	\(\mathbf q(\boldsymbol\alpha)>0\).
	
	We first prove necessity. Assume that there exists a nonnegative
	\(\mathbf p\) satisfying \eqref{eq:appendix_pf_ineq}. According to the
	PF theorem\cite{berman1994nonnegative}, \(\mathbf H(\boldsymbol\alpha)\) has a
	nonnegative left Perron vector \(\mathbf u\) such that
$
	\mathbf u^T\mathbf H(\boldsymbol\alpha)
	=
	\rho(\mathbf H(\boldsymbol\alpha))\mathbf u^T. $
	Multiplying \eqref{eq:appendix_pf_ineq} by \(\mathbf u^T\) yields
	\begin{align}
	\left(1-\rho(\mathbf H(\boldsymbol\alpha))\right)\mathbf u^T\mathbf p
	\ge
	\mathbf u^T\mathbf q(\boldsymbol\alpha).
	\end{align}
Since \(\mathbf u\ge0\), \(\mathbf u\neq \mathbf 0\), and
\(\mathbf q(\boldsymbol\alpha)>0\), we have
\(\mathbf u^T\mathbf q(\boldsymbol\alpha)>0\).
Therefore, the above inequality implies
\(\rho(\mathbf H(\boldsymbol\alpha))<1\).
	
	We next prove sufficiency. If $\rho(\mathbf H(\boldsymbol\alpha))<1$,
	then the Neumann series yields
	$
	(\mathbf I-\mathbf H(\boldsymbol\alpha))^{-1}
	=
	\sum_{n=0}^{\infty}\mathbf H^n(\boldsymbol\alpha)\ge0.
	$
	Thus
	$
	\mathbf p^\star
	=
	(\mathbf I-\mathbf H(\boldsymbol\alpha))^{-1}\mathbf q(\boldsymbol\alpha)
	\ge0
	$
	and directly satisfies
	$\mathbf p^\star=\mathbf H(\boldsymbol\alpha)\mathbf p^\star+
	\mathbf q(\boldsymbol\alpha)$, so it is feasible.\\
\vspace{-2ex}

	It remains to show minimality. Let \(\mathbf p\ge0\) be any vector satisfying
	\eqref{eq:appendix_pf_ineq}. Since \(\mathbf H(\boldsymbol\alpha)\) is elementwise nonnegative,
	it preserves componentwise inequalities under left multiplication. Hence, $
	\mathbf p
	\ge
	\mathbf H(\boldsymbol\alpha)\mathbf p
	+
	\mathbf q(\boldsymbol\alpha)
	\ge
	\mathbf H^2(\boldsymbol\alpha)\mathbf p
	+
	\mathbf H(\boldsymbol\alpha)\mathbf q(\boldsymbol\alpha)
	+
	\mathbf q(\boldsymbol\alpha).
	$

	Repeating this for any \(m\ge0\), we obtain
	\begin{align}
	\mathbf p
\!	\ge \!
	\sum_{n=0}^{m}\mathbf H^n(\boldsymbol\alpha)\mathbf q(\boldsymbol\alpha)
	\!+\!
	\mathbf H^{m+1}(\boldsymbol\alpha)\mathbf p
\!	\ge\!
	\sum_{n=0}^{m}\mathbf H^n(\boldsymbol\alpha)\mathbf q(\boldsymbol\alpha).
	\vspace{-1ex}
	\end{align}
	Letting \(m\to\infty\), we obtain
$
	\mathbf p\ge
	\sum_{n=0}^{\infty}\mathbf H^n(\boldsymbol\alpha)\mathbf q(\boldsymbol\alpha)
	=
	\mathbf p^\star .
	$
	Hence, \(\mathbf p^\star\) is the componentwise minimal power
	vector.
	
	Finally, since $\alpha_{\ell k}\ge0$
	and any  feasible power vector  satisfies $\mathbf p\ge\mathbf p^\star$,
	the AP power constraints are feasible if and only if
	$\sum_{k\in\mathcal U\cap\mathcal K_\ell}
	\alpha_{\ell k}p_k^\star\le P_\ell$
	for all $\ell$.
\end{myproof}


\vspace{-5ex}

\section{Proof of Proposition~2} \label{App2}
\vspace{-2ex}
\begin{myproof}

Let \(\rho=\rho(\mathbf H(\boldsymbol\alpha))\), with left and right
Perron vectors \(\mathbf u\) and \(\mathbf v\).
Since \(\beta_{\ell k}>0\)
and \(\alpha_{\ell k}>0\) for \(\ell\in\mathcal S_k\), 
\(b_{jk}>0\) for \(j\ne k\). Hence, when \(d_k>0\), all off-diagonal
entries of \(\mathbf H(\boldsymbol\alpha)\) are positive, so
\(\mathbf H(\boldsymbol\alpha)\) is irreducible and its Perron root is
simple.
The first-order eigenvalue perturbation formula applies
\cite{stewart1990matrix}:
\begin{align}
	\frac{\partial \rho}{\partial \alpha_{\ell r}}
	=
	\frac{
		\mathbf u^T
		\left(
		\frac{\partial \mathbf H}{\partial \alpha_{\ell r}}
		\right)
		\mathbf v
	}{
		\mathbf u^T\mathbf v
	}
	=
	\frac{
		\sum_{k\in\mathcal U}
		\sum_{j\in\mathcal U}
		u_k
		\frac{\partial H_{kj}}{\partial \alpha_{\ell r}}
		v_j
	}{
		\mathbf u^T\mathbf v
	}.
	\label{eq:perron_grad_basic}
\end{align}

The entry \(H_{kj}\) captures the coupling of
UE \(j\)'s allocated power to UE \(k\)'s SINR constraint. 
Specifically, $\alpha_{\ell r}$ affects column $r$ of $\mathbf H$ by changing the interference linked to  UE $r$, and row $r$ through the SINR coefficient $d_r$. Thus, we obtain
\begin{align}
	\mathbf u^T
	\left(
	\frac{\partial \mathbf H}{\partial \alpha_{\ell r}}
	\right)
	\mathbf v
	=
	v_r
	\sum_{k\ne r}
	u_k
	\frac{\partial H_{kr}}{\partial \alpha_{\ell r}}
	+
	u_r
	\sum_{j\ne r}
	\frac{\partial H_{rj}}{\partial \alpha_{\ell r}}
	v_j .
	\label{eq:grad_decomp}
\end{align}

For \(k\ne r\), differentiating the column-\(r\) entries gives
\begin{align}
	\frac{\partial H_{kr}}{\partial \alpha_{\ell r}}
	=
	\frac{\Gamma}{d_k}
	\left(
	\mathbf 1_{\{t_k=t_r\}}
	c_{rk}\sqrt{\frac{\gamma_{\ell k}}{\alpha_{\ell r}}}
	+
	\frac{1}{N}\beta_{\ell k}
	\right).
	\label{eq:col_derivative}
\end{align}
Moreover, since
$
d_r=c_{rr}^2-\frac{\Gamma}{N}b_{rr},
$
we have
\begin{align}
	\frac{\partial d_r}{\partial \alpha_{\ell r}}
	=
	c_{rr}\sqrt{\frac{\gamma_{\ell r}}{\alpha_{\ell r}}}
	-
	\frac{\Gamma}{N}\beta_{\ell r}.
	\label{eq:den_derivative}
\end{align}
Because \(H_{rj}\) depends on \(\alpha_{\ell r}\) only through \(d_r\)
for \(j\ne r\), and \(\sum_{j\ne r}H_{rj}v_j=(\mathbf H\mathbf v)_r\),
the row contribution becomes
\vspace{-0ex}
\begin{align}
	u_r
	\sum_{j\ne r}
	\frac{\partial H_{rj}}{\partial \alpha_{\ell r}}v_j
	=
	-u_r
	\frac{(\mathbf H\mathbf v)_r}{d_r}
	\left(
	c_{rr}\sqrt{\frac{\gamma_{\ell r}}{\alpha_{\ell r}}}
	-
	\frac{\Gamma}{N}\beta_{\ell r}
	\right).
	\label{eq:row_derivative}
\end{align}

Combining \eqref{eq:perron_grad_basic}--\eqref{eq:row_derivative}, we
obtain
\begin{align}
	\frac{\partial \rho}{\partial \alpha_{\ell r}}
	=
	\frac{T_{\ell r}^{\rm col}+T_{\ell r}^{\rm den}}
	{\mathbf u^T\mathbf v},
\end{align}
where
$
	T_{\ell r}^{\rm col}
	\!=\!
	v_r
	\sum_{k\ne r}
	u_k
	\frac{\Gamma}{d_k}
	\left(
	\mathbf 1_{\{t_k=t_r\}}
	c_{rk}\sqrt{\frac{\gamma_{\ell k}}{\alpha_{\ell r}}}
	\!+\!
	\frac{1}{N}\beta_{\ell k}
	\right),\\
	T_{\ell r}^{\rm den}
	\!=\!
	-u_r
	\frac{(\mathbf H\mathbf v)_r}{d_r}
	\left(
	c_{rr}\sqrt{\frac{\gamma_{\ell r}}{\alpha_{\ell r}}}
	\!-\!
	\frac{\Gamma}{N}\beta_{\ell r}
	\right).
$

Define the EG
direction
\begin{align}
\alpha_{\ell r}(\eta)
=
\frac{\alpha_{\ell r}\exp(-\eta g_{\ell r})}
{\sum_{m\in\mathcal S_r}\alpha_{mr}\exp(-\eta g_{mr})},
\quad \ell\in\mathcal S_r .
\end{align}

Let
$
\bar g_r=\sum_{m\in\mathcal S_r}\alpha_{mr}g_{mr}.
$
Differentiating at \(\eta=0\) gives
$
\left.
\frac{d\alpha_{\ell r}(\eta)}{d\eta}
\right|_{\eta=0}
=
-\alpha_{\ell r}(g_{\ell r}-\bar g_r).
$
By the chain rule,  we have 
\vspace{-0ex}
\begin{align}
	\left.
	\frac{d}{d\eta}
	\rho(\mathbf H(\boldsymbol\alpha(\eta)))
	\right|_{\eta=0}
	&=
	-\sum_{r\in\mathcal U}
	\sum_{\ell\in\mathcal S_r}
	\alpha_{\ell r}(g_{\ell r}-\bar g_r)^2
	\le 0.
\end{align}
Thus, the EG direction is non-ascent, with strict descent unless
\(g_{\ell r}\) is constant over each simplex
\(\{\alpha_{\ell r}\}_{\ell\in\mathcal S_r}\).
\end{myproof}

\vspace{-2ex}

\section{SOCP-Based APC Benchmark}\label{app3}
\vspace{-1ex}
Let \(a_{\ell k}\!\!=\!\!\sqrt{\rho_{\ell k}}\) and \(\mathcal U_t\!\triangleq\!\mathcal U\cap\mathcal G_t\). For $k\in\mathcal U_t$, the SINR constraint admits  the second-order cone (SOC) form
\begin{align}
	\| \mathbf A_{k,t}\mathbf a_t+\mathbf b_{k,t}\|_2
	\le
	\sum_{\ell\in\mathcal S_k}
	a_{\ell k}\sqrt{\gamma_{\ell k}},
	\label{eq:groupwise_socp}
\end{align}
where \(\mathbf a_t\in\mathbb R_+^{n_t}\) stacks
\(\{a_{\ell j}\!\!\!:j\in\!\!\!\mathcal U_t,\ell\!\!\in\mathcal S_j\}\), with
\(n_t\!\!\!\!\!=\!\!\!\!\!\sum_{j\in\mathcal U_t}|\mathcal S_j|\). 
The SOC vector comprises coherent entries 
$
\left\{
\sqrt{\Gamma}
\sum_{\ell\in\mathcal S_j}
a_{\ell j}\sqrt{\gamma_{\ell k}}
\right\}_{j\in\mathcal U_t\setminus\{k\}},
$ the
non-coherent entries
$
\left\{
\sqrt{\frac{\Gamma}{N}}\,
a_{\ell j}\sqrt{\beta_{\ell k}}
\right\}_{j\in\mathcal U_t, \,\ell\in\mathcal S_j},
$
and one constant entry
$
\sqrt{\frac{\Gamma B_{k,t}^{\mathrm{ext}}}{N}},
$
where
$
B_{k,t}^{\mathrm{ext}}
\!=\!
\sigma^2\!+\!
\sum_{j\in\mathcal U\setminus\mathcal U_t}
\sum_{\ell\in\mathcal S_j}
\rho_{\ell j}\beta_{\ell k}.
$
Here, $B_{k,t}^{\mathrm{ext}}$ remains fixed during each group-wise SOCP update.

For each  \(\mathcal U_t\), the  SOCP minimizes
\(\sum_{k\in\mathcal U_t}\sum_{\ell\in\mathcal S_k}a_{\ell k}^2\)
subject to \eqref{eq:groupwise_socp} and the remaining AP power budgets. If infeasible, a slack-relaxed SOC problem removes the UE
with the largest residual violation. Remaining sets are
merged and checked by a global
SOCP. If infeasible, UEs are iteratively
removed based on SINR violation and interference
impact until feasibility is achieved.       The group-wise and global SOCPs roughly scale as
\(\mathcal O((C|\mathcal U_t|)^3)\) and
\(\mathcal O((C|\mathcal U|)^3)\) per solve, respectively~\cite{bental2001lectures}.

\bibliographystyle{IEEEtran}
\vspace{-2ex}
\bibliography{IEEEabrv,Refer_PA}

\end{document}